\documentclass[12pt,reqno]{amsart}
\usepackage[letterpaper,hmargin=1.285in,top=1.54in,bottom=1.46in]{geometry}
\usepackage{amsmath,amssymb,amsthm}
\usepackage{setspace}
\SetSinglespace{1.291}
\usepackage{mathpazo,microtype}
\usepackage{etoolbox,needspace,booktabs}
\makeatletter
\patchcmd{\section}{\scshape}{\bfseries}{}{\PackageWarning{preamble}{Section heading patch failed}}
\renewcommand{\@secnumfont}{\bfseries}
\makeatother
\renewcommand{\footnotesize}{\normalsize}
\usepackage[authoryear,round]{natbib}
\usepackage{pgfplots}
\usepackage{accsupp}
\definecolor{linkink}{RGB}{20,64,105}
\pgfplotsset{compat=1.16}
\usepackage[colorlinks=true,linkcolor=linkink,citecolor=linkink,urlcolor=linkink,
            filecolor=linkink,hyperfootnotes=false,breaklinks]{hyperref}
\patchcmd{\abstract}{\Small}{\normalsize}{}{\PackageWarning{preamble}{Abstract font patch failed}}
\theoremstyle{plain}
\newtheorem{theorem}{Theorem}

\newtheorem{lemma}{Lemma}

\newcommand{\E}{\mathbb E}
\newcommand{\dd}{\,\mathrm d}
\hypersetup{pdfauthor={M. Bumin Yenmez},pdftitle={Market Unraveling and the Cost of Prevention}}
\title[Market unraveling and the cost of prevention]{Market Unraveling and the Cost of Prevention}
\author{M. Bumin Yenmez}
\thanks{Department of Economics, Washington University in St.~Louis, USA.
Also affiliated with Durham University, UK, and \"Ozye\u{g}in University, T\"urkiye.
\href{mailto:bumin@wustl.edu}{\texttt{bumin@wustl.edu}}.
I used Claude and ChatGPT to help revise the exposition, formulate and check arguments, and check references. I take full responsibility for the content.}
\date{}
\begin{document}
\begin{abstract}
Can an efficient, truthful clearinghouse prevent unraveling without an expected outside subsidy? We study one-to-one matching with transfers in a market where firms and workers have independent types and can sign outside the clearinghouse. If partners can sign before learning their \mbox{types}, the clearinghouse can prevent unraveling without a subsidy for every distribution of types if and only if each feasible pair includes someone with no alternative partner. Once each knows its own type, the same guarantee holds if and only if no agent has more than one feasible partner, whether or not partners know each other's types. Yet in some markets, the effect of learning depends on the distribution of types. For some distributions, the clearinghouse needs a subsidy before partners learn their types and none when each knows only its own type. For others, the reverse holds.


\end{abstract}
\maketitle
\clearpage

\section{Introduction}

Many markets match agents through a centralized clearinghouse, such as an auction, a residency match, or an online platform. Two agents may both gain by bypassing it and signing directly, to avoid its fees or to secure each other before rivals can compete. Organizers often try to stop such deals. For example, clients and freelancers who meet on Upwork generally must make payments through the platform for two years unless they pay a conversion fee.\footnote{See Upwork, \href{https://support.upwork.com/hc/en-us/articles/360043723533}{``What Is the Upwork Conversion Fee?''}, accessed December~27,~2026.} We call the two sides firms and workers. A clearinghouse prevents unraveling if no firm and worker can agree on an early contract that both strictly prefer to waiting. Each partner compares signing with waiting given what it knows at the time and assuming that everyone else waits. Can an efficient, truthful clearinghouse prevent unraveling without an expected outside subsidy?

We study one-to-one matching with transfers. A firm and a worker can match only if they form a feasible partnership. For example, a worker may be qualified for only some jobs or may have interviewed with only some firms. We take the feasible partnerships as given. Each agent's type specifies how much it values each feasible partner. Types are independent across agents. Whether the clearinghouse needs a subsidy depends on which partnerships are feasible and on what the partners know when they can sign. Under \emph{ex ante contracting}, the partners decide whether to sign before either learns its type. Under \emph{interim contracting}, each knows only its own type. They decide simultaneously whether to sign at a given wage, without prior communication. Under \emph{bilateral verification}, they also know each other's types.

We require the clearinghouse to match agents efficiently and to make truthful reporting a dominant strategy. Truthful reporting thus remains optimal regardless of what agents know about each other's types. Under these requirements, each agent earns its Vickrey--Clarke--Groves (VCG) payoff plus a rebate. The VCG payoff is the amount by which the agent's own values raise the maximum total match value. Each agent's VCG payment to the clearinghouse is its match value minus its VCG payoff. The clearinghouse's designer can condition the rebate only on others' reports \citep{holm} and must offer a nonnegative rebate to ensure participation at every report profile. Partners who sign early forgo both their VCG payoffs and their rebates. The clearinghouse can use its VCG revenue to finance the rebates needed to deter every pair. It needs an outside subsidy if the expected cost of these rebates exceeds expected revenue.

We characterize the markets in which expected revenue suffices for every distribution of types, allowing the rebates to depend on the distribution. Under ex ante contracting, revenue always suffices if and only if each feasible pair includes someone with no alternative partner. Under interim contracting, revenue always suffices if and only if no two feasible partnerships share an agent. The same condition applies under bilateral verification (\autoref{th:finance}). If no two partnerships share an agent, each partner earns its full match value by waiting, so no pair gains by signing early whatever the partners know. Otherwise the clearinghouse may need a subsidy even under interim contracting.

Thus the clearinghouse can guarantee self-financing in fewer markets once agents learn their own preferences. Yet for some distributions of types, it may need a subsidy under ex ante contracting and none under interim contracting. This can happen if and only if both members of some feasible pair have alternative partners. For other distributions of types, the clearinghouse may need a subsidy under interim contracting and none under ex ante contracting. This can happen if and only if two feasible partnerships share an agent. Each outcome arises on a nonempty open set of priors with everywhere positive densities. On that set, the clearinghouse has revenue to spare in the regime without a subsidy. Under bilateral verification, the clearinghouse needs at least as large a subsidy as in either of the other regimes. On both open sets, it needs a strictly larger one (\autoref{th:separation}).

Why can private information have opposite effects? A firm's decision to sign matters only if the worker also accepts. Although the partners decide simultaneously, the firm therefore conditions on her acceptance. Her acceptance can signal that signing early is more likely to raise their joint payoff. Preventing unraveling may then cost more than ex ante.

Private information can also make agreement harder. Each partner may pretend to value the match less to obtain better terms. This incentive can prevent the partners from exploiting their joint gains, even with the help of a mediator. Deterring them may then cost less than ex ante. Under bilateral verification, neither partner can misrepresent its preferences to the other. They can therefore agree on a wage whenever they expect to gain jointly by signing early (\autoref{sec:star}).

\textbf{Related literature.} Our question connects three strands of the literature. The first concerns early contracting. Firms may sign early to compete for workers \citep{rx} or limit poaching \citep{vohra}. Early contracts can also provide insurance against uncertainty about future productivity \citep{lr}. Greater disclosure \citep{os} and strategic complementarities among early offers \citep{ep} can induce early contracting. In \citet{fainmesser}, workers can credibly convey information to connected firms.

In the second, researchers ask whether matching outcomes can withstand early contracts. In \citet[Theorem~3]{dulivne}, transfers adjust to support a stable matching after new agents arrive. If everyone else waits, no early contract makes both partners better off. Here we must preserve truthfulness when adjusting transfers. \citet[Theorem~3]{yenmez} shows how an efficient, truthful clearinghouse can prevent ex ante blocking and balance its budget in expectation when each agent's values are independent and identically distributed across partners. He considers complete markets with equal numbers on both sides or ex ante symmetry within sides. We solve his linear program for arbitrary feasible partnerships and product priors. For each matching, we add up the expected joint gains of its pairs from signing early, before rebates. The largest sum is the minimum expected cost of rebates ex ante (\autoref{lem:ea}). We characterize the cost under bilateral verification by a similar linear program (\autoref{lem:verification}).

\citet{liu24} surveys work on stability in matching markets with incomplete information. In an early contribution, \citet[Definition~10]{yenmez} asks whether a firm and a worker can block a truthful matching mechanism before participating. The partners can sign at a wage of zero, each conditioning on the other's willingness to sign. With a single firm and independent types, Yenmez shows that the clearinghouse can deter such blocks and balance its budget in expectation when workers' values are identically distributed and satisfy a bound on conditional means (Proposition~3). He leaves endogenous wages for future work (p.~131). Allowing partners to choose their wage can make a subsidy necessary under interim contracting even when no pair blocks at a wage of zero without rebates (\autoref{tab:rankings}, first prior).

\citet{pv} study whether traders can leave a centralized market for a competing mechanism. As under interim contracting here, each trader conditions on the others' willingness to participate. They show that a dominant-strategy incentive-compatible, ex post individually rational mechanism that runs no deficit at any report profile and does not depend on the distribution of types can be blocked at some atomless distribution (Theorem~3). Here the rebates may depend on the distribution, and the budget need only balance in expectation.

\citet{MM94} characterize when efficient, truthful mechanisms with ex post participation can balance the budget in expectation. \citet{yenmezfinancing} studies the budget required for efficient trade at every report profile. Here the clearinghouse can match agents efficiently without a deficit at any report profile \citep[Theorem~3(1)]{yenmez2015}. The question is whether expected VCG revenue also covers the cost of deterring early contracts.

The third deals with collusion and the cost of deterring coalitions. In an exchange economy, \citet{rvohra} requires incentive compatibility within deviating coalitions. In an assignment game, \citet{forges} shows that the ex ante incentive-compatible core and the incentive-compatible coarse core are nonempty when coalitions use Bayesian incentive-compatible mechanisms. The former need not ensure participation after agents learn their types. Under the latter, with full support, every type of every member of a blocking coalition of two or more agents must gain. Here some types may accept while others refuse, so acceptance can convey information. \citet{pavlov} and \citet{ck} show how a seller can exploit private information among colluding bidders to protect revenue. Similarly, a firm and a worker may fail to agree because each can pretend to be less eager to sign.

\citet{jst} derive the minimum subsidy under ex ante collusion (Corollary~2). Their designer must cover each coalition's expected contribution to welfare and respect the budget at every message profile. Ours must cover each feasible pair's expected production ex ante and meet the budget in expectation (\autoref{lem:ea}). In Remark~2, they explain why private information can weaken holdout threats relative to mutual knowledge of values. We compare the same partners before either learns its values and after each learns only its own. Given the feasible partnerships, we determine whether learning can create the need for a subsidy and whether it can eliminate an ex ante need for one.

\section{Model}\label{sec:model}

Consider a one-to-one matching market with finite, nonempty sets of firms and workers. A firm and a worker can match inside or outside the clearinghouse only if they form a feasible partnership. We take the set $E$ of feasible partnerships as given. We use $i$ and $j$ for firms, $a$ and $b$ for workers, and $s$ and $t$ for agents on either side. Write $st\in E$ if $s$ and $t$ are feasible partners. A matching is a subset of $E$ in which no agent has more than one partner.

Agents have quasilinear preferences. Agent $s$ values a match with $t$ at $u_s(t)\in[0,1]$ and remaining unmatched at zero. Its payoff is its match value plus its net transfer. The type of agent $s$ is its vector $u_s$ of values for its feasible partners. Types are independent across agents. An agent's values for different partners may be correlated. Let $\mu_s$ denote the distribution of agent $s$'s type and $\mu=\prod_s\mu_s$ the common prior. Each agent can report any value in $[0,1]$ for each feasible partner. We call the set of all such reports the agent's \emph{report domain}.

The designer chooses a direct mechanism. For each profile of reports to the clearinghouse, the mechanism selects a matching and specifies a finite transfer for each agent. The matching and transfers must be measurable functions of the reports. The mechanism must satisfy three properties on the full report domain, even at type profiles outside the support of $\mu$. A mechanism is \emph{efficient} if it selects a matching that maximizes total reported match value at every report profile. It is \emph{truthful} if reporting truthfully is a dominant strategy for each agent. It is \emph{ex post individually rational} if each agent earns a nonnegative payoff by reporting truthfully, whatever the others report. We hold efficiency fixed to isolate the cost of preventing unraveling. We do not ask whether the designer could reduce the subsidy by sacrificing some surplus.

For each $st\in E$, a match between $s$ and $t$ produces $\phi_{st}=u_s(t)+u_t(s)$. At a type profile $u=(u_s)_s$, the \emph{efficient surplus} $V(u)$ is the maximum total match value over all matchings. To compute agent $s$'s payoff under the zero-pivot Vickrey--Clarke--Groves (VCG) rule, we ask how much $V$ falls when $s$ reports zero for every partner. We write $0_s$ for that report and $u_{-s}$ for the other agents' reports. At $0_s$, agent $s$ can still match, and its partner's value counts toward surplus. Agent $s$'s VCG payoff is
\[
 m_s(u)=V(u)-V(0_s,u_{-s}).
\]

Agent $s$'s VCG payment to the clearinghouse is $V(0_s,u_{-s})$ minus the other agents' total match value at the chosen matching. The same matching is feasible when $s$ reports zero, so the payment is nonnegative. Each agent's payment equals its match value minus its VCG payoff. Expected VCG revenue is therefore
\[
 S=\E[V]-\sum_s\E[m_s]\geq 0.
\]

Since each agent's report domain is convex, we can apply \citeauthor{holm}'s (\citeyear{holm}) characterization of Groves mechanisms. Under any efficient and truthful mechanism, agent $s$'s payoff from reporting truthfully is
\[
 v_s(u)=m_s(u)+h_s(u_{-s}),
\]
where $h_s$ depends only on the other agents' reports. When agent $s$ has type $0_s$, its VCG payoff is zero, so it earns $h_s(u_{-s})$ by reporting truthfully. Since the mechanism is measurable, so is $h_s$. Ex post individual rationality requires $h_s(u_{-s})\geq0$ for every $u_{-s}$. We call $h_s(u_{-s})$ agent $s$'s \emph{rebate}.

Conversely, the designer can choose any finite, measurable, nonnegative rebates of this form. At each report profile, the mechanism selects an efficient matching, breaks ties according to a fixed order, and reduces each agent's VCG payment by its rebate. An agent cannot change its rebate by changing its own report, so truthful reporting remains a dominant strategy. Each agent earns at least its VCG payoff, which is nonnegative, so the mechanism is ex post individually rational. We ask whether expected VCG revenue suffices to pay for the rebates needed to prevent unraveling.\footnote{At each profile, total rebates equal the designer's net payment to agents plus VCG revenue. Since each agent's VCG payment lies between zero and its match value, VCG revenue is bounded. Thus, if the designer's expected net payment is finite, each nonnegative rebate is integrable.}

\section{Early contracts and unraveling}\label{sec:regimes}

We study three contracting regimes that differ in what the partners know when they can sign.

Before reporting their types to the clearinghouse, a firm $i$ and a worker $a$ with $ia\in E$ can sign a contract at a wage $w\in\mathbb R$. The wage may be negative, so either partner may pay the other. The designer does not observe their negotiations. If they agree, they match with each other outside the clearinghouse. The firm earns $u_i(a)-w$, and the worker earns $u_a(i)+w$. If they fail to agree, both enter the clearinghouse and report truthfully.\footnote{Under dominant-strategy incentive compatibility, each partner finds it optimal to report truthfully even after learning about the other's type. Under Bayesian incentive compatibility, truthful reporting may cease to be optimal if failed negotiations change beliefs, as \citet[Section~4]{pv} observe.}

A feasible pair \emph{blocks} a mechanism if the partners can agree with positive probability on an early contract that both strictly prefer to waiting. Each partner compares the expected payoffs from signing and from truthful participation using the information it has when it agrees. A mechanism \emph{deters} a pair if the pair cannot block it. It \emph{prevents unraveling} if it deters every feasible pair. We consider only deviations by a single pair, with all other agents waiting.

Under \emph{ex ante contracting}, the partners can agree on a wage before either learns its type. If they expect to produce more together than they expect to earn in total by waiting, they can choose a wage that makes both strictly better off. Thus a mechanism deters the pair if and only if
\[
 \E[v_i+v_a]\ge \E[\phi_{ia}].
\]

Under \emph{interim contracting}, each partner knows its own type but not the other's. We test each possible wage $w$ separately. Within each test, the wage is fixed, so it conveys no information about either partner's type. The partners decide simultaneously whether to accept it, without prior communication. They sign if and only if both accept.\footnote{We use \emph{interim contracting} without qualification for the single-wage game. For mediation, see \autoref{app:mediation}.}

The firm knows what it would earn by signing, but its payoff from waiting can depend on the worker's type. The firm's decision matters only if the worker accepts, and her willingness to sign can tell the firm something about her type. Conditioning on her acceptance can therefore raise or lower the firm's expected payoff from waiting.

The pair blocks if and only if there exist a wage $w$ and \emph{acceptance sets} $\mathcal A_i$ of firm types and $\mathcal A_a$ of worker types, each of positive probability, such that
\begin{align*}
 \mathcal A_i&=\{u_i:u_i(a)-w>\E[v_i\mid u_i,\,u_a\in\mathcal A_a]\},\\
 \mathcal A_a&=\{u_a:u_a(i)+w>\E[v_a\mid u_a,\,u_i\in\mathcal A_i]\}.
\end{align*}

The two equations describe a fixed point. Suppose the worker accepts exactly when her type lies in $\mathcal A_a$. For each firm type $u_i$, we average $v_i$ over $u_{-i}$ conditional on $u_a\in\mathcal A_a$. The types that strictly prefer signing to waiting form $\mathcal A_i$. When we make the same comparison for each worker type, now conditioning on $u_i\in\mathcal A_i$, we must recover the original set $\mathcal A_a$.

A partner's expected gain from accepting rather than refusing equals the probability that the other accepts times the expected gain from signing conditional on that event. Hence, when rebates are integrable, the pair blocks if and only if the game at some wage has a Bayesian Nash equilibrium in which indifferent types wait and the partners sign with positive probability.\footnote{\citet{dv} use a similar conditional acceptance criterion to define a credible objection in an exchange economy. In a matching market with transfers, \citet[Definition~10]{yenmez} uses the same criterion for a firm and a worker who can match at a wage of zero.}

Under \emph{bilateral verification}, each partner knows both types before the pair chooses a wage. They know what they would produce together and evaluate their payoffs from waiting by averaging over the other agents' types. If their joint production exceeds the sum of those expected payoffs, they can choose a wage that makes both strictly better off. Thus a mechanism deters the pair if and only if
\begin{equation}\label{eq:verified}
 \E[v_i+v_a\mid u_i,u_a]\ge\phi_{ia}\qquad\text{almost surely}.
\end{equation}

Suppose a mechanism deters the pair under bilateral verification. By averaging \eqref{eq:verified} over all types, we obtain the ex ante condition. Under interim contracting, a block would give each partner a strictly positive expected gain conditional on both accepting. But if we average \eqref{eq:verified} over that same event, the sum of their expected gains is at most zero because the wage cancels. Thus any rebates that deter a pair under bilateral verification also deter it ex ante and under interim contracting.

\textbf{Financing.} A mechanism's expected rebate bill is $\sum_s\E[h_s]$. Let $K_L$ be the infimum of the expected rebate bill over mechanisms that prevent unraveling in regime $L$, where $\mathrm A$, $\mathrm I$, and $\mathrm R$ denote ex ante contracting, interim contracting, and bilateral verification. The clearinghouse can use its expected VCG revenue $S$ to pay the rebates, so the infimum expected outside subsidy is
\[
 \sigma_L=\max\{K_L-S,0\}.
\]
By the averaging argument, $K_{\mathrm A}\leq K_{\mathrm R}$ and $K_{\mathrm I}\leq K_{\mathrm R}$. Either $K_{\mathrm A}$ or $K_{\mathrm I}$ can exceed the other (\autoref{th:separation}).

We say that a contracting regime is \emph{self-financing} at a prior if some mechanism prevents unraveling in that regime with an expected rebate bill of at most $S$. If $K_L<S$, the clearinghouse can prevent unraveling without a subsidy. If $K_L>S$, it needs one. If $K_L=S$, the regime is self-financing if and only if some mechanism attains the infimum. The designer can always attain $K_{\mathrm A}$ (\autoref{lem:ea}).

The clearinghouse may retain a surplus. Ex ante and under bilateral verification, the designer can instead return any expected surplus as a constant rebate and balance the budget in expectation. The additional rebate preserves both deterrence inequalities. Under interim contracting, even a constant increase in one partner's rebate can change which types accept a wage and hence what acceptance reveals. We leave open whether the designer can always return the surplus and still deter every feasible pair.

\section{When does expected revenue suffice?}\label{sec:star}

We ask which contracting regimes are self-financing at every prior, allowing the rebates to depend on the prior. The answer is the same if we consider only \emph{regular} priors, those for which each agent's type has a positive density throughout its report domain.

\begin{theorem}[Self-financing for every prior]\label{th:finance}
\textup{(i)} Ex ante contracting is self-financing at every regular prior if and only if each feasible pair includes an agent with no alternative partner.

\smallskip\noindent\textup{(ii)} Interim contracting is self-financing at every regular prior if and only if no agent has more than one feasible partner. The same equivalence holds under bilateral verification.
\end{theorem}

Ex ante, only expected rebates matter for deterrence. The designer can therefore minimize the rebate bill with constant rebates (\autoref{lem:ea}). Suppose each feasible pair includes someone with no alternative partner. If an agent has several feasible partners, each of them can match only with that agent. The expected VCG revenue from this group covers each pair's expected joint gain before rebates. The designer can therefore deter all these pairs by returning that revenue to the common partner. A pair with no alternatives needs no rebate. If both members of some feasible pair have alternatives, we can choose a prior at which expected revenue falls short of the rebates needed to deter that pair.

With disjoint pairs, no agent pays under VCG. Each earns its full match value, so no pair can block even under verification. When two firms compete for a worker, signing early can save the hiring firm a VCG payment. She may turn down a firm when she prefers its rival, so her acceptance can raise the pair's expected joint gain before rebates. Her rebate helps deter both firms but cannot depend on her report. A firm's rebate can depend on it but helps deter only that firm. Expected revenue that suffices ex ante may then fall short under interim contracting. Bilateral verification cannot lower the cost of deterrence (\autoref{sec:regimes}), so the same condition applies. We prove \autoref{th:finance} in \autoref{app:finance}.

The clearinghouse can guarantee self-financing in fewer markets under interim contracting than ex ante. Yet at some priors, it may need a subsidy ex ante and none under interim contracting. We use the weak topology to describe small changes in the prior.

\begin{theorem}[Private information and the need for a subsidy]\label{th:separation}
\textup{(i)} There is a nonempty relatively open set of regular priors on which
\[
 K_{\mathrm A}<S<K_{\mathrm I}<K_{\mathrm R},\qquad 0=\sigma_{\mathrm A}<\sigma_{\mathrm I}<\sigma_{\mathrm R}
\]
if and only if some agent has at least two feasible partners.

\smallskip\noindent\textup{(ii)} There is a nonempty relatively open set of regular priors on which
\[
 K_{\mathrm I}<S<K_{\mathrm A}<K_{\mathrm R},\qquad 0=\sigma_{\mathrm I}<\sigma_{\mathrm A}<\sigma_{\mathrm R}
\]
if and only if both members of some feasible pair have an alternative partner. In this case, the same inequalities hold at a discrete product prior and at every sufficiently close product prior in the weak topology.
\end{theorem}

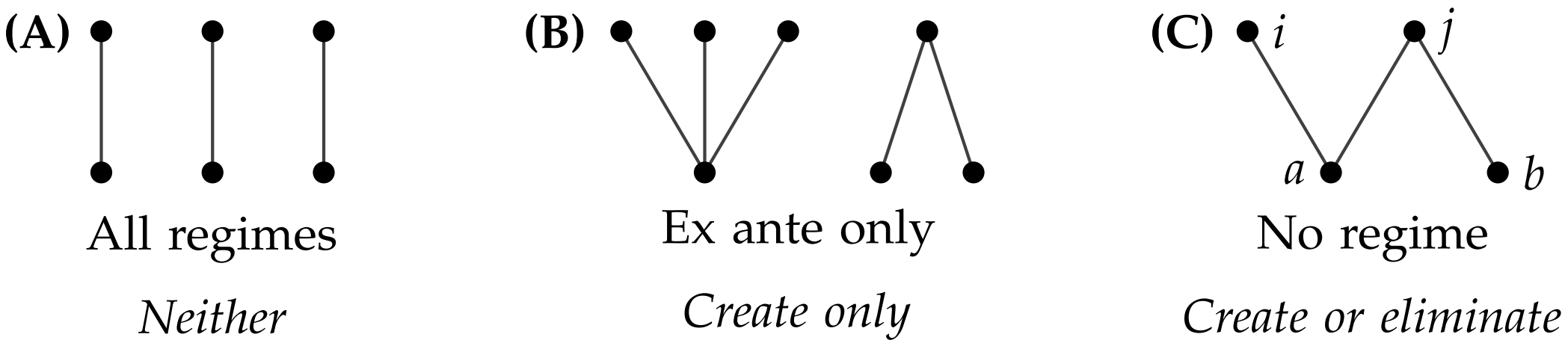
\begin{figure}[htbp]
\centering
\BeginAccSupp{method=pdfstringdef,Alt={A. Disjoint pairs. Self-financing in all regimes. Learning cannot create or eliminate a need for a subsidy. B. Two stars. Self-financing for every prior only ex ante. Learning can create a need for a subsidy but cannot eliminate one. C. A path from firm i to worker a to firm j to worker b. No regime is self-financing for every prior. Learning can create or eliminate the need for a subsidy.}}
\begin{tikzpicture}[x=0.82cm,y=1.25cm,
  agent/.style={circle,fill=black,inner sep=0pt,minimum size=5.5pt},
  e/.style={line width=0.8pt,black!75}]
\begin{scope}[xshift=0cm]
 \node[font=\footnotesize\bfseries,anchor=north west,inner sep=0pt] at (-1.07,1.13) {(A)};
 \foreach \x in {0,1.2,2.4}{\draw[e] (\x,1)--(\x,0); \node[agent] at (\x,1){}; \node[agent] at (\x,0){};}
 \node[font=\footnotesize,align=center,text width=4.4cm] at (1.2,-0.72) {All regimes\\[3pt]\textit{Neither}};
\end{scope}
\begin{scope}[xshift=4.6cm]
 \node[font=\footnotesize\bfseries,anchor=north west,inner sep=0pt] at (-1.07,1.13) {(B)};
 \draw[e] (0,1)--(0.9,0); \draw[e] (0.9,1)--(0.9,0); \draw[e] (1.8,1)--(0.9,0);
 \node[agent] at (0,1){}; \node[agent] at (0.9,1){}; \node[agent] at (1.8,1){}; \node[agent] at (0.9,0){};
 \draw[e] (3.3,1)--(2.8,0); \draw[e] (3.3,1)--(3.8,0);
 \node[agent] at (3.3,1){}; \node[agent] at (2.8,0){}; \node[agent] at (3.8,0){};
 \node[font=\footnotesize,align=center,text width=4.4cm] at (1.9,-0.72) {Ex ante only\\[3pt]\textit{Create only}};
\end{scope}
\begin{scope}[xshift=10.14cm]
 \node[font=\footnotesize\bfseries,anchor=north west,inner sep=0pt] at (-1.07,1.13) {(C)};
 \draw[e] (0,1)--(0.9,0); \draw[e] (0.9,0)--(1.8,1); \draw[e] (1.8,1)--(2.7,0);
 \node[agent] at (0,1){}; \node[agent] at (0.9,0){}; \node[agent] at (1.8,1){}; \node[agent] at (2.7,0){};
 \node[anchor=west,inner sep=6pt] at (0,1) {$i$};
 \node[anchor=east,inner sep=6pt] at (0.9,0) {$a$};
 \node[anchor=west,inner sep=6pt] at (1.8,1) {$j$};
 \node[anchor=west,inner sep=6pt] at (2.7,0) {$b$};
 \node[font=\footnotesize,align=center,text width=4.4cm] at (1.35,-0.72) {No regime\\[3pt]\textit{Create or eliminate}};
\end{scope}
\end{tikzpicture}
\EndAccSupp{}
\caption{Self-financing and private information. Firms are in the top row and workers in the bottom row. Lines connect feasible partners. Below each panel we list the regimes that are self-financing at every prior (\autoref{th:finance}). In italics we indicate whether learning only one's own type can create or eliminate the need for a subsidy relative to ex ante contracting (\autoref{th:separation}).}\label{fig:networks}
\end{figure}

If learning can eliminate the need for a subsidy at one prior, as in part~(ii), it can create that need at another, as in part~(i). The converse fails in panel~(B) of \autoref{fig:networks}.

In panel~(C), both $a$ and $j$ have alternatives. Learning creates the need for a subsidy under the first prior in \autoref{tab:rankings} and eliminates it under the second.

\begin{table}[!t]
\centering
\caption{Outside subsidies under two priors with the same feasible partnerships}\label{tab:rankings}
\setlength{\tabcolsep}{2pt}
\begin{tabular*}{\linewidth}{@{\extracolsep{\fill}}lll@{}}
\toprule
& First prior & Second prior\\
\midrule
\textit{Match values} & & \\
$u_i(a)$ & $1$ & $1/2$\\
$(u_j(a),u_j(b))$ & $(1,0)$ & $(3/4,0)$ with probability $3/4$\\
& & $(0,0)$ with probability $1/4$\\
$(u_a(i),u_a(j))$ & $(0,0)$ with probability $1/2$ & $(0,3/4)$ with probability $3/4$\\
& $(1,0)$ with probability $1/4$ & $(0,0)$ with probability $1/4$\\
& $(0,1)$ with probability $1/4$ & \\
$u_b(j)$ & $0$ & $1/2$\\
\midrule
Expected VCG revenue & $1/2$ & $15/32$\\
\textit{Outside subsidy} & & \\
\quad Ex ante contracting & $0$ & $3/32$\\
\quad Interim contracting & $1/6$ & $0$\\
\quad Bilateral verification & $1/2$ & $5/32$\\
\bottomrule
\end{tabular*}
\par\smallskip
\begin{minipage}{\linewidth}
\textit{Note.} The feasible pairs form the path $i$--$a$--$j$--$b$.\newline Values without probabilities are certain.
\end{minipage}
\end{table}

\textbf{An example.} Firms $i$ and $j$ can both hire worker $a$, but only $j$ can hire worker~$b$. Under the first prior, only $a$ has private information. Both firms are known to value hiring her at one, but the mechanism must remain truthful on their full report domains. If $a$ values a firm at one, we call it her favorite. Without rebates, she earns one by waiting if she has a favorite and zero otherwise, so no pair blocks at a wage of zero. When she has no favorite, the hiring firm pays one under VCG. She and either firm then gain one jointly by signing early. Otherwise their joint gain is zero. Ex ante, paying her the expected revenue of $1/2$ deters both firms.

An interim block requires a wage above her rebate and below one. She then accepts with probability $3/4$, refusing only when she favors the rival. Her acceptance raises the probability that she has no favorite, and hence the pair's expected joint gain before rebates, from $1/2$ to $(1/2)/(3/4)=2/3$. The minimum rebate bill rises to $2/3$ and, under bilateral verification, to one (\autoref{sec:example}).

In any market where two partnerships share an agent, we can draw their values jointly as in the first prior and set all other values to zero. At all sufficiently close regular priors, the clearinghouse still needs a subsidy under interim contracting. At some of these priors, it has revenue to spare ex ante (\autoref{app:information}).

Under the second prior, $a$ and $j$ draw their values for each other independently. Each value is high ($3/4$) with probability $3/4$ and low (zero) otherwise. Their VCG payoffs are $1/2$ each if both are high and zero otherwise. Before rebates, they expect to gain $9/16$ jointly by signing ex ante, more than the expected revenue of $15/32$. Under interim contracting, suppose the designer offers each a rebate of $1/4$ if the other reports high and zero otherwise. The rebates cost $3/8$ in expectation, leaving $3/32$ to spare. They deter the other two pairs even under bilateral verification.\footnote{The designer can return the remaining $3/32$ to firm $i$ as a constant rebate. This preserves \eqref{eq:verified} for $i$ and $a$ and leaves the other two pairs' payoffs unchanged.}

Why can $a$ and $j$ not block at a single wage? With these rebates, they gain $1/2$ jointly when their values differ and nothing otherwise. Only a high type would pay. A low type needs more than $1/4$ to forgo its rebate, but a high type would accept the same payment. The payer gains $3/4$ before payment against a low type and zero otherwise. Its expected gain is $(1/4)(3/4)=3/16<1/4$.

The pair cannot block even with a mediator. A high type can imitate a low type. On the same terms, the high type gains at least $1/4$ more from signing. Since high types are three times as likely as low types, preventing imitation would require giving them more than the pair has to divide. Under bilateral verification, imitation is impossible and the minimum rebate bill rises to $5/8$ (\autoref{sec:path}).

\autoref{th:finance}\textup{(ii)} and \autoref{th:separation}\textup{(ii)} still hold if we replace interim contracting with mediation (Appendices~\ref{app:mediation} and~\ref{app:proofs}). At the priors we construct for \autoref{th:separation}\textup{(i)}, the clearinghouse still needs a subsidy under mediation. We do not establish that bilateral verification requires a larger subsidy than mediation there.

To prove \autoref{th:separation}\textup{(i)}, we use a fixed-point argument to find mutually consistent acceptance sets (\autoref{lem:fixed}). For part~\textup{(ii)}, we must rule out profitable agreements even when the partners agree with arbitrarily small probability. We bound the approximation error in expected gains in proportion to the probability of agreement, uniformly over all proposed agreements (\autoref{app:reversal}).

\section{Conclusion}\label{sec:design}

Whether an efficient, truthful clearinghouse can prevent unraveling without an outside subsidy depends on who competes for whom and on what the partners know when they can sign. The competition that generates the clearinghouse's revenue can also give partners a reason to sign early. Before agents learn their types, the clearinghouse can guarantee self-financing at every prior if and only if each feasible pair includes someone with no alternative partner. Under interim contracting and bilateral verification, the clearinghouse can do so if and only if no two partnerships share an agent (\autoref{th:finance}). Yet in every market where it lacks that guarantee ex ante, learning only one's own type can eliminate the need for a subsidy at one prior and create it at another (\autoref{th:separation}).

For a given market and prior, expected VCG revenue is the same in all three contracting regimes. What can change is the cost of inducing agents to wait. When each partner knows only its own type, each may have an incentive to appear less eager to sign to obtain better terms. These incentives can prevent agreement even when the partners have something to gain jointly and can enlist the help of a mediator. Private information can also make unraveling more costly to prevent. A worker's willingness to sign can signal that she and the firm have more to gain jointly by bypassing the clearinghouse than they expected ex ante. Under bilateral verification, the partners can divide any expected joint gain through the wage, so preventing unraveling costs at least as much as under either of the other two regimes.

We characterize the cost of preventing unraveling ex ante and under bilateral verification (Lemmas~\ref{lem:ea} and~\ref{lem:verification}). A corresponding characterization under interim contracting remains open. For a given market, which features of the distribution of types determine whether learning creates or eliminates the need for a subsidy?

The designer must always give agents an incentive to report truthfully to the clearinghouse. Yet the designer may dispense with an outside subsidy precisely because the agents have incentives to mislead each other.

\appendix
\counterwithin{lemma}{section}
\counterwithin{equation}{section}

\section{Proof of Theorem 1}\label{app:finance}

\subsection{The ex ante and verification costs}\label{sec:exante}
Ex ante, only expected rebates matter for deterrence. Before rebates, the expected joint gain to a feasible pair $st$ from signing early is $\bar g_{st}=\E[\phi_{st}-m_s-m_t]$. Although we consider one pair at a time, the same rebates must deter every pair. A single rebate to a worker can help deter her from signing early with any of several firms. For disjoint pairs, we must cover each pair's expected gain separately.

\begin{lemma}\label{lem:ea}
Under ex ante contracting, the minimum expected rebate bill needed to prevent unraveling is
\[
 K_{\mathrm A}=\max_{\nu}\sum_{st\in\nu}\bar g_{st},
\]
where $\nu$ ranges over all matchings, including the empty matching.
\end{lemma}

\begin{proof}[Proof of \autoref{lem:ea}]
Let $k_s=\E[h_s]$ denote agent $s$'s expected rebate. A mechanism deters a feasible pair $st$ if and only if $k_s+k_t\geq\bar g_{st}$. By \autoref{sec:model}, the designer can choose any nonnegative vector $k=(k_s)_s$ through constant rebates. We minimize $\sum_s k_s$ subject to these pairwise inequalities and nonnegativity. By choosing sufficiently large constant rebates, the designer can satisfy all the constraints. Since the objective is bounded below by zero, the linear program attains its minimum.

A \emph{fractional matching} assigns nonnegative weights to feasible pairs so that the weights on each agent's partnerships sum to at most one. By linear programming duality, the minimum equals the maximum weighted sum of the pairs' expected gains over fractional matchings. Since the bipartite matching polytope is integral, we can choose a matching at the optimum.
\end{proof}

At a given prior, ex ante contracting is therefore self-financing if and only if, for every matching, expected efficient surplus covers the expected production of the matched pairs and the expected VCG payoffs of the unmatched agents. To see this, we substitute for $\bar g_{st}$ and $S$ in $\sum_{st\in\nu}\bar g_{st}\leq S$ and cancel the matched agents' expected VCG payoffs. Neither \autoref{lem:ea} nor this characterization requires independence across agents. For a general treatment of linear programming in mechanism design, see \citet{vohra2011}.

We use the next lemma in \autoref{app:proofs}. Under bilateral verification, the expected joint gain before rebates for partners of types $x$ and $y$ is
\[
 g_{st}(x,y)=\E[\phi_{st}-m_s-m_t\mid u_s=x,u_t=y].
\]
We average over the other agents' types, using independence. By \eqref{eq:verified}, the partners' conditional expected rebates must cover this gain.

Let $\kappa_{st}(x,y)=\kappa_{ts}(y,x)$ be the weight on pair $st$. Since $s$'s rebate cannot depend on $s$'s report, we average the weights on its partnerships over its own type, holding all other reports fixed. Nonnegative measurable weights are \emph{admissible} if, for each agent $s$,
\[
 \sum_{t:\,st\in E}\int\kappa_{st}(x,u_t)\dd\mu_s(x)\leq 1
 \qquad\text{for almost every }u_{-s}.
\]
An individual weight can exceed one. When we sum the weighted deterrence inequalities and average over $s$'s type, the total weight on $h_s(u_{-s})$ is at most one for almost every $u_{-s}$. Constant admissible weights are exactly the fractional matchings.

\begin{lemma}\label{lem:verification}
For every prior, the infimum expected rebate bill under verification is
\[
 K_{\mathrm R}=\sup_{\kappa}\sum_{st\in E}
 \E[\kappa_{st}(u_s,u_t)g_{st}(u_s,u_t)],
\]
where the supremum is over admissible weights. Restricting the weights to constants gives $K_{\mathrm A}$. If the prior has finite support, both the infimum and the supremum are attained.
\end{lemma}

\begin{proof}[Proof of \autoref{lem:verification}]
Since $\E[g_{st}]=\bar g_{st}$, constant weights give the fractional matching problem in the proof of \autoref{lem:ea}.

\textit{Lower bound.} Admissibility implies that each weight has expectation at most one. Since the gains are bounded, the weighted gains are integrable. Multiply each deterrence inequality in \eqref{eq:verified} by the pair's weight and take expectations. Summing over pairs gives
\[
 \sum_{st\in E}\E[\kappa_{st}g_{st}]
 \leq\sum_{st\in E}\E[\kappa_{st}(h_s+h_t)].
\]
Collect each agent's terms. Given $u_{-s}$, the rebate $h_s$ is fixed and, by independence, $u_s$ has law $\mu_s$. Thus the right side equals
\[
 \sum_s\E\left[h_s(u_{-s})\sum_{t:\,st\in E}
 \int\kappa_{st}(x,u_t)\dd\mu_s(x)\right]\leq\sum_s\E[h_s]
\]
by admissibility and nonnegative rebates.

\textit{Finite support.} Minimize the expected bill over nonnegative rebates subject to deterrence. Use only types of positive probability. Multiply each constraint by the probability $\mu_s(x)\mu_t(y)$ of its type pair before assigning it the dual variable $\kappa_{st}(x,y)$. The coefficient on $h_s(u_{-s})$ in the weighted sum is
\[
 \mu_{-s}(u_{-s})\sum_{t:\,st\in E}\sum_x\mu_s(x)\kappa_{st}(x,u_t),
\]
where $\mu_{-s}$ is the joint law of the other agents' types. Dividing by the objective coefficient $\mu_{-s}(u_{-s})$ gives admissibility. Large constant rebates are feasible and costs are nonnegative, so linear programming duality gives equality and attainment. Set rebates to zero off the support of the other agents' types.

\textit{Arbitrary priors.} Efficient surplus is a maximum of finitely many continuous functions on a compact domain. Hence surplus and VCG payoffs are uniformly continuous. So is each $g_{st}$ since we average over a fixed distribution. Given $\varepsilon>0$, choose one finite measurable partition per agent with cells of diameter small enough that every $g_{st}$ varies by at most $\varepsilon$ on each pair of cells. A common diameter bound suffices since there are finitely many pairs.

Use the independent cell indices as types in the finite program, omitting null cells. On each cell pair, replace $g_{st}$ by its conditional mean. Let $P_\varepsilon$ be the common value of the program and its dual. Write $K^*$ for the supremum in the lemma.

To bound $K^*$ from below, extend the optimal dual weights as constants on cell pairs, using zero if either cell is null. Averaging over types then gives the same sums as averaging over cells, preserving admissibility and the objective value $P_\varepsilon$.

To bound $K_{\mathrm R}$ from above, use the optimal rebates from the finite program. Each agent's rebate depends only on the other agents' cells. Set it to zero if any of those cells is null. The expected bill is $P_\varepsilon$. By independence, conditioning on the partners' exact types leaves the distribution of the remaining agents' cells unchanged. Thus the partners' conditional expected rebates together cover the cell mean of $g_{st}$ almost surely. Adding $\varepsilon/2$ to each rebate covers any shortfall, since $g_{st}$ differs from this mean by at most $\varepsilon$. With $D$ agents, we obtain
\[
 P_\varepsilon\leq K^*\leq K_{\mathrm R}\leq P_\varepsilon+D\varepsilon/2.
\]
Thus $0\leq K_{\mathrm R}-K^*\leq D\varepsilon/2$ for every $\varepsilon>0$, so $K_{\mathrm R}=K^*$.
\end{proof}

\subsection{When can one rebate deter several pairs?}
Agents linked by a chain of feasible partnerships belong to the same \emph{component}. A component is a \emph{star} if at most one of its agents has more than one feasible partner. If there is such an agent, we call it the \emph{center} of the star. In a star with a single partnership, either agent can serve as the center. An isolated agent forms a star of its own and serves as its center. We call all other agents in the star its \emph{leaves}. We also call feasible partnerships \emph{edges}. Every edge in a star includes a leaf. Conversely, suppose each feasible pair includes someone with no alternative partner. If an agent has several feasible partners, each of those partners can match only with that agent. Hence every component is a star.

Every feasible pair in a star includes the center. Ex ante, the designer can minimize the expected rebate bill by paying only the center, and the star's expected VCG revenue covers that bill.

\begin{proof}[Proof of \autoref{th:finance}]
\textup{(i)} For sufficiency, fix any product prior. Suppose each feasible pair includes an agent with no alternative partner. Then every component is a star. Since agents can match only within their components, efficient surplus and VCG revenue are additive across components. Each agent's VCG payoff depends only on the reports in its component. By \autoref{lem:ea}, we can also minimize the ex ante rebate bill separately in each component, since we can choose a matching independently in each.

Fix a star with center $c$ and at least one leaf. Write $V$ and $S$ for the star's efficient surplus and expected VCG revenue. Since every matching in the star contains at most one pair, the minimum expected rebate bill is $\max\{0,\max_\ell\bar g_{c\ell}\}$ by \autoref{lem:ea}. The designer can pay this amount as a constant rebate to the center alone.

We show that $\bar g_{c\ell}\leq S$ for every leaf $\ell$. Since unmatched agents earn zero under VCG, at most one leaf earns a positive VCG payoff. If another leaf $\ell'\ne \ell$ earns a positive payoff, then
\[
 V(u)-m_{\ell'}(u)=V(0_{\ell'},u_{-\ell'})\geq\phi_{c\ell}(u),
\]
because $c$ and $\ell$ can still match when $\ell'$ reports zero. If all other leaves earn zero, $V(u)\geq\phi_{c\ell}(u)$ by efficiency. In either case, the joint production of $c$ and $\ell$ plus the other leaves' VCG payoffs cannot exceed the star's efficient surplus. Subtracting $m_c+m_\ell$ and taking expectations, we obtain
\[
 \bar g_{c\ell}\leq\E[V]-\E[m_c]-\sum_{\ell'}\E[m_{\ell'}]=S,
\]
where the sum ranges over all leaves, including $\ell$. Since $S\geq0$, expected VCG revenue covers the minimum rebate bill in every star. Isolated agents need no rebates.

For necessity, suppose firm $j$ and worker $a$ can match and each has another feasible partner. Let $i$ be another firm that can hire $a$, and let $b$ be another worker whom $j$ can hire. Their feasible partnerships include the path $i$--$a$--$j$--$b$ in panel (C) of \autoref{fig:networks}.

On this path, generalize the second prior in \autoref{tab:rankings} by allowing the probability $\pi$ of a high value to satisfy $2/3\leq\pi<1$ (\autoref{sec:path}). For every additional feasible partnership, assign both partners a value of zero for each other. Efficient surplus is the same with or without these partnerships, even when an agent reports zero. Hence all VCG payoffs remain unchanged. No additional pair can gain jointly by signing early. As we calculate in \autoref{sec:path},
\[
 K_{\mathrm A}-S=\pi(1-\pi)/2>0.
\]
Expected VCG revenue and each pair's expected gain before rebates are continuous in the prior. By \autoref{lem:ea}, $K_{\mathrm A}$ is the maximum of finitely many continuous functions and is therefore continuous. We can thus approximate this prior by regular priors at which $K_{\mathrm A}>S$.

\textup{(ii)} Suppose no agent has more than one feasible partner. Matching every feasible pair is efficient, and no agent pays under VCG. Each agent therefore earns its full match value. No pair can gain jointly by signing early, even under verification. Hence $K_{\mathrm A}=K_{\mathrm I}=K_{\mathrm R}=0$ for every product prior.

Conversely, suppose some agent has at least two feasible partners. In \autoref{app:information}, we construct regular priors at which $K_{\mathrm I}>S$ (\autoref{th:separation}\textup{(i)}). Since $K_{\mathrm I}\leq K_{\mathrm R}$, the clearinghouse also needs a subsidy under bilateral verification.
\end{proof}

\section{Robustness to negotiation}\label{app:mediation}

\citet{myerson} studies blocking through incentive-compatible mediation plans in games with incomplete information. A revelation-principle argument gives necessary conditions for a pair to block through voluntary negotiations. We use these conditions to rule out such blocks in \mbox{Sections~\ref{sec:path}} and~\ref{app:reversal}.

Each partner knows its own type before deciding whether to negotiate. In voluntary negotiations, the partners may use a mediator and learn from each other's actions and messages. At any given history, the actions and messages available to a partner do not depend on its type. They pay only each other. Neither partner nor the mediator receives additional information about types from outside the negotiations. Any random draws used in negotiations are independent of types. Payments depend only on these draws and the negotiation history. If either partner opts out or negotiations fail, the partners pay each other nothing and report truthfully to the clearinghouse.

We test mechanisms against a larger class of agreements than voluntary negotiations allow. We allow transfers upon disagreement and require only interim participation. Each partner must be willing to participate given its own type but may prefer to reject some agreements after learning more. Any mechanism that passes this test also deters voluntary blocks, so its expected rebate bill is an upper bound on the cost of deterring them. We restrict attention to clearinghouse mechanisms with finite expected rebate bills.

Fix a feasible pair $st$. Suppose $s$ has type $x$ and $t$ has type $y$. Before transfers between the partners, agent $s$'s expected gain from signing rather than waiting is
\[
 G_s(x,y)=\E[u_s(t)-v_s\mid u_s=x,u_t=y],
\]
where we average over the other agents' types. Define $G_t(y,x)$ analogously. Let $q(x,y)\in[0,1]$ denote the probability of agreement given these types. Write $\tau_s(x,y)$ and $\tau_t(y,x)$ for the partners' expected net transfers, averaging over both agreement and disagreement. We call $(q,\tau_s,\tau_t)$ a \emph{schedule} and require it to be measurable, with integrable transfers. Since the partners pay only each other, $\tau_s(x,y)+\tau_t(y,x)=0$.

Agent $s$ can imitate type $x'$ throughout negotiations and still report its true type $x$ to the clearinghouse if negotiations fail. Given the partner's type, the imitator obtains the same probability of agreement and expected transfer as type $x'$, but its gain from signing depends on its true type $x$. By independence, types $x$ and $x'$ face the same distribution of partner types. The expected gains over waiting when $s$ imitates $x'$ or $t$ imitates $y'$ are, respectively,
\begin{align*}
 U_s(x;x')&=\int [q(x',y)G_s(x,y)+\tau_s(x',y)]\,\dd\mu_t(y),\\
 U_t(y;y')&=\int [q(x,y')G_t(y,x)+\tau_t(y',x)]\,\dd\mu_s(x).
\end{align*}
Write $U_s(x)=U_s(x;x)$ and $U_t(y)=U_t(y;y)$ for the expected gains without imitation.

For agent $s$, we impose the participation and imitation constraints
\begin{align*}
 U_s(x)&\ge0 &&\text{for }\mu_s\text{-almost every }x,\\
 U_s(x)&\ge U_s(x;x') &&\text{for }(\mu_s\otimes\mu_s)\text{-almost every }(x,x').
\end{align*}
We impose analogous constraints on $t$. The pair has a \emph{mediated block} if, under some schedule satisfying these constraints, the partners agree with positive probability and their expected gains sum to a strictly positive amount, $\E U_s+\E U_t>0$.

Consider an equilibrium of voluntary negotiations in which transfers are integrable and each partner strictly prefers signing to waiting whenever it consents with positive probability of agreement. If the partners agree with positive probability, we call the equilibrium a \emph{voluntary block}.

Fix a voluntary block. Conditional on $x$ and $y$, average the indicator of agreement and the two net transfers over equilibrium play. All three are zero if either partner opts out or negotiations fail. The resulting $q(x,y)$, $\tau_s(x,y)$ and $\tau_t(y,x)$ define a measurable schedule with integrable transfers.

Given $x$ and $y$, whether the partners agree depends only on random draws independent of types. Agreement therefore conveys no further information about the other agents' types. Agent $s$'s conditional expected gain over waiting is $q(x,y)G_s(x,y)+\tau_s(x,y)$. Averaging over $y$ gives $U_s(x)$.

Either partner can opt out and receive its payoff from waiting, so the participation constraints hold. For $\mu_s$-almost every $x'$, equilibrium transfers are integrable conditional on $u_s=x'$. Fix such an $x'$. Agent $s$ of type $x$ can copy the entire strategy of type $x'$, including whether to negotiate, which messages to send and when to consent. For $\mu_t$-almost every $y$, this gives $s$ the agreement probability $q(x',y)$ and expected transfer $\tau_s(x',y)$. Since $s$ still reports $x$ to the clearinghouse if negotiations fail, its expected gain over waiting is $U_s(x;x')$. In equilibrium, $U_s(x)\geq U_s(x;x')$ for $\mu_s$-almost every $x$. Fubini's theorem gives the imitation constraint for almost every $(x,x')$. The same argument applies to $t$.

Given what it knows when it consents, each partner expects a strict gain from signing whenever agreement has positive probability. Since disagreement yields no gain and the partners agree with positive probability, $\E U_s>0$ and $\E U_t>0$. Hence every voluntary block is a mediated block.

In the single-wage game, imitating another type amounts to adopting that type's decision to accept or refuse the wage. Since each type already chooses optimally between these actions, every single-wage block is a mediated block.

Now suppose a mechanism deters the pair under bilateral verification. By \eqref{eq:verified}, $G_s(x,y)+G_t(y,x)\leq0$ for almost every pair of types. The partners' transfers cancel, so
\[
 \E U_s+\E U_t=\int q(x,y)[G_s(x,y)+G_t(y,x)]\,\dd(\mu_s\otimes\mu_t)(x,y)\leq0.
\]
The same rebates therefore deter the pair under mediation.

Write $K_{\mathrm M}$ for the infimum expected rebate bill over mechanisms under which no feasible pair has a mediated block, and let $\sigma_{\mathrm M}=\max\{K_{\mathrm M}-S,0\}$. It follows that $K_{\mathrm I}\leq K_{\mathrm M}\leq K_{\mathrm R}$. In particular, the equivalence in \autoref{th:finance}\textup{(ii)} also holds under mediation. If no two partnerships share an agent, zero rebates suffice even under verification. Otherwise we can choose a regular prior with $K_{\mathrm I}>S$ by \autoref{th:separation}\textup{(i)}.

\section{Proof of Theorem 2}\label{app:proofs}
As shown in \autoref{app:finance}, $K_{\mathrm I}=0$ if no two partnerships share an agent, so the inequalities in part~\textup{(i)} cannot hold. If every component is a star, ex ante contracting is self-financing, so $K_{\mathrm A}\leq S$ and the inequalities in part~\textup{(ii)} cannot hold.

For sufficiency, we first derive the subsidies under the two priors in \autoref{tab:rankings} (Sections~\ref{sec:example} and~\ref{sec:path}). We embed the relevant partnerships in the given market by assigning zero values to all additional partnerships before perturbing the prior.

In \autoref{app:mediation}, we prove that $K_{\mathrm I}\leq K_{\mathrm M}\leq K_{\mathrm R}$. For part~\textup{(ii)}, we prove the stronger comparison
\[
 K_{\mathrm I}\leq K_{\mathrm M}<S<K_{\mathrm A}<K_{\mathrm R},\qquad 0=\sigma_{\mathrm I}=\sigma_{\mathrm M}<\sigma_{\mathrm A}<\sigma_{\mathrm R}.
\]
We do not assume continuity of $K_{\mathrm I}$ or $K_{\mathrm M}$.

In \autoref{app:blocks}, we give sufficient conditions under which we can require selected types to accept and find mutually consistent acceptance decisions for all types. We use these conditions in \autoref{app:information} to find an interim block near the first prior and prove part~\textup{(i)}. In \autoref{app:reversal}, we prove part~\textup{(ii)} near the second prior. We bound the errors in expected gains uniformly over proposed agreements and in proportion to the probability of agreement.

\subsection{When private information creates a need for a subsidy}\label{sec:example}
Under the first prior, $j$ and $b$ value each other at zero. Omitting $b$ changes neither efficient surplus nor any other agent's VCG payoff. Since $b$ always reports the same type, the designer learns nothing from her report. Nor can $j$ and $b$ gain jointly by signing early. We can therefore omit $b$ without changing $K_{\mathrm A}$, $K_{\mathrm I}$ or $K_{\mathrm R}$. We generalize the first prior in \autoref{tab:rankings} by allowing $J$ firms and a probability $p$ that the worker has no favorite.

Each of $J\geq2$ firms values hiring worker $a$ at one. With probability $p\in(0,1)$, she values every job at zero and so has no favorite. Otherwise she values one job at one and the rest at zero, with each firm equally likely to be her favorite. All agents retain their full report domains.

When the worker has no favorite, every agent earns zero under VCG and the hiring firm pays the clearinghouse one. Otherwise the worker and her favorite firm each earn one and no one pays. Thus $S=p$. Since the designer can condition the worker's rebate only on the firms' constant reports, she receives a constant $k_a$. The designer can condition each firm's rebate on the worker's report. Let $k_j$ denote firm $j$'s expected rebate.

\textbf{Ex ante contracting.} Before rebates, the worker and firm $j$ gain one jointly by signing when she has no favorite and nothing otherwise. Hence the designer deters the pair if and only if $k_j+k_a\geq p$. By promising the worker $p$, the designer deters every pair and spends exactly the expected revenue.

\textbf{Interim contracting.} At a wage $k_a<w\leq k_a+1$, the worker accepts exactly when she has no favorite or favors firm $j$, with probability $\rho=p+(1-p)/J$. Conditional on acceptance, the probability that the worker has no favorite rises from $p$ to $p/\rho$. Before rebates, the firm gains $1-w$ if she has no favorite and loses $w$ if she favors it, for a conditional expected gain of $p/\rho-w$.

How much does the firm expect to forgo in rebates conditional on the worker's acceptance? Since rebates are nonnegative, the conditional expected rebate cannot exceed $k_j/\rho$. The designer attains this bound by paying the firm $k_j/p$ only when the worker reports zero for every job. For the firm to decline at wages arbitrarily close to $k_a$ from above, we need
\[
 \frac{k_j}{\rho}\geq\frac{p}{\rho}-k_a,
 \qquad\text{or equivalently}\qquad k_j+\rho k_a\geq p.
\]
With these rebates the condition suffices throughout the interval. At $w\leq k_a$ the worker declines, and at $w>k_a+1$ the firm loses.

\textbf{Bilateral verification.} Before rebates, the partners gain jointly from signing if and only if the worker has no favorite. The worker then forgoes $k_a$, and the firm forgoes at most $k_j/p$. The same rebate rule attains this bound. Hence the designer can deter the pair if and only if $k_j+pk_a\geq p$.

\textbf{Whom should the designer pay?} Until the firms need no rebates, each additional unit promised to the worker reduces the required expected rebate to each firm by one unit ex ante, by $\rho$ units under interim contracting, and by $p$ units under verification. Since $J>1$ and $J\rho=1+(J-1)p>1$, the designer pays only the worker ex ante and under interim contracting. Under verification, the designer pays each firm one when the worker has no favorite if $Jp<1$ and the worker one unconditionally if $Jp>1$. At equality either policy is optimal.

We obtain the minimum expected rebate bills
\[
 K_{\mathrm A}=p,\qquad K_{\mathrm I}=\frac{p}{\rho}=\frac{Jp}{1+(J-1)p},\qquad K_{\mathrm R}=\min\{1,Jp\}.
\]
Thus $K_{\mathrm A}=S<K_{\mathrm I}<K_{\mathrm R}$ for every $p\in(0,1)$. Ex ante, the worker's optimal rebate equals the prior probability $p$ that she has no favorite. Under interim contracting, it equals the posterior probability $p/\rho$ that she has no favorite, conditional on her acceptance of a wage just above that rebate.

\subsection{When private information eliminates the subsidy}\label{sec:path}
Consider the same four agents and three feasible partnerships as in \autoref{tab:rankings} (panel (C) of \autoref{fig:networks}). We call $ja$ the middle pair and $ia$ and $jb$ the outer pairs.

We generalize the second prior in \autoref{tab:rankings}. Firm $i$ values $a$ at $1/2$, and worker $b$ values $j$ at $1/2$. Both $a$ and $j$ value their alternatives at zero. Independently, each values the other at $3/4$ with probability $\pi$ (the high type, $H$) and at zero otherwise (the low type, $L$). We consider $2/3\leq\pi<1$, including $\pi=3/4$ as in \autoref{tab:rankings}.

The two outer pairs produce one together. The efficient matching pairs $a$ with $j$ if both are high and contains both outer pairs otherwise. We calculate VCG payoffs by setting each report in turn to zero.
\[
\begin{array}{ccccc}
\toprule
\text{Types of }j,a & V & m_i=m_b & m_j=m_a & \text{VCG revenue}\\
\midrule
LL & 1 & 1/2 & 0 & 0\\
LH,HL & 1 & 1/4 & 0 & 1/2\\
HH & 3/2 & 0 & 1/2 & 1/2\\
\bottomrule
\end{array}
\]
For example, when $a$ and $j$ have different types and $i$ reports zero, the efficient matching instead pairs $a$ with $j$. Surplus falls from one to $3/4$, so $i$ earns $1/4$ under VCG. The clearinghouse collects $1/2$ unless both $a$ and $j$ are low, so
\[
 S=\tfrac12[1-(1-\pi)^2]=\pi-\pi^2/2.
\]

\textbf{Ex ante contracting.} Before rebates, $a$ and $j$ gain nothing jointly by signing when both are low, $3/4$ when their types differ, and $1/2$ when both are high. Each outer pair gains $1/4$ when the types of $a$ and $j$ differ and nothing otherwise. Thus in every state $a$ and $j$ gain at least as much together as the two outer pairs combined. By \autoref{lem:ea},
\[
 K_{\mathrm A}=\bar g_{ja}=2\pi(1-\pi)\tfrac34+\pi^2\tfrac12
 =3\pi/2-\pi^2.
\]
Even to deter $a$ and $j$ alone, the clearinghouse needs an outside subsidy of $K_{\mathrm A}-S=\pi(1-\pi)/2>0$.

\textbf{The designer's rebates.} The designer offers rebates only to $a$ and $j$. Each receives $1/4$ if the other reports a high value to the clearinghouse and zero otherwise. These rebates cost $\pi/2$ in expectation. The clearinghouse has exactly the amount of the ex ante subsidy left over, since $S-\pi/2=K_{\mathrm A}-S$.

Consider $i$ and $a$. Before rebates, they expect to gain $\pi/4$ jointly if $a$ is low and $(1-\pi)/4$ if she is high. In either case, $a$ expects a rebate of $\pi/4$ because $j$'s type is independent of hers. Since $\pi\geq1/2$, the worker's expected rebate covers the pair's expected joint gain in either case. The mechanism therefore deters this pair even under bilateral verification. The same argument applies to $j$ and $b$.

Worker $a$ and firm $j$ gain nothing jointly by signing when their types coincide. When their types differ, they produce $3/4$ together, and only the low type forgoes a rebate of $1/4$. They therefore gain $1/2$ jointly.

\textbf{Mediated negotiation.} We test the rebates against mediated blocks, which include all single-wage blocks. When their types differ, the partners could divide their joint gain by compensating the low type for the forgone rebate. A high type, however, can imitate a low type throughout negotiations and still report truthfully to the clearinghouse if negotiations fail. 

Consider any proposed mediated block. Let $M$ denote the probability that the partners agree and their types differ. Since the partners pay only each other, they have $M/2$ in expected gains to divide.

To determine how much of these gains the high types must receive, let $q_s(x,y)$ denote the probability of agreement when $s\in\{j,a\}$ has type $x$ and its partner has type $y$. Following \autoref{app:mediation}, write $U_s(x)$ for the expected gain of type $x$ without imitation. Given the partner's type, a high type that imitates a low type faces the same agreement probability and expected net transfer as the low type, including any transfers upon disagreement. Upon agreement, the imitator also forgoes the same rebate because the designer conditions it only on the partner's report.

The imitator values the match $3/4$ more than the low type does. Both earn zero under VCG against a low partner. Against a high partner, the imitator forgoes an additional VCG payoff of $1/2$, so its gain from signing exceeds the low type's by $1/4$. Since a high type must not gain by imitating a low type, we need
\[
 U_s(H)\geq U_s(L)+(1-\pi)\tfrac34 q_s(L,L)+\pi\tfrac14 q_s(L,H).
\]
A low type must be willing to participate, so $U_s(L)\geq0$. Consequently,
\[
 \E U_s=\pi U_s(H)+(1-\pi)U_s(L)\geq\frac{\pi^2}{4}q_s(L,H).
\]
We add the inequalities for $a$ and $j$ and use $M=\pi(1-\pi)[q_a(L,H)+q_j(L,H)]$ to obtain
\[
 \tfrac12 M=\E U_a+\E U_j\geq\frac{\pi}{4(1-\pi)}M.
\]

For $\pi>2/3$, this inequality is impossible if $M>0$, and if $M=0$ the partners have no joint gains to divide. Hence the pair has no mediated block. At $\pi=2/3$, add $\eta>0$ to each middle agent's rebate in every state. Both types forgo the same extra rebate, so the lower bound remains $M/2$. Yet expected joint gains fall to $M/2-2\eta Q$, where $Q$ is the probability of agreement. Thus $Q$ must be zero. The rebates then cost $\pi/2+2\eta$ for arbitrarily small $\eta$. Throughout the range, we therefore obtain
\[
 K_{\mathrm I}\leq K_{\mathrm M}\leq\pi/2<S<K_{\mathrm A}.
\]

\textbf{Bilateral verification.} Once $a$ and $j$ can verify each other's preferences, a high type can no longer pretend to be low. With the rebates of $1/4$ against high reports, they can limit agreement to the states in which their types differ and gain $1/2$ jointly each time.

Consider any rebate policy. Since $i$ and $b$ have constant types, each middle agent's rebate depends only on the other's report on the support of the prior. For $s\in\{j,a\}$, let $r_s(H)$ and $r_s(L)$ denote the rebates $s$ receives when the other reports high and low, respectively.

By \eqref{eq:verified}, the designer must cover the partners' joint gains in each mixed state and when both are high. Hence
\[
\begin{aligned}
 r_a(H)+r_j(L)&\geq3/4,\\
 r_a(L)+r_j(H)&\geq3/4,\\
 r_a(H)+r_j(H)&\geq1/2.
\end{aligned}
\]
To apply \autoref{lem:verification}, assign masses $1-\pi$, $1-\pi$ and $2\pi-1$ to the three states in the order above. On the middle pair, divide each mass by the probability of its state to obtain the weight. Set all other weights to zero. The masses sum to $\pi$ for each high type and $1-\pi$ for each low type, exactly their probabilities. Hence the weights are admissible and
\[
 K_{\mathrm R}\geq2(1-\pi)\tfrac34+(2\pi-1)\tfrac12=1-\pi/2.
\]

The designer can attain this bound by retaining the rebate of $1/4$ against a high report and paying each partner $1/2$ against a low report. The designer meets all three constraints with equality and continues to deter both outer pairs, since neither $a$ nor $j$ receives less than before. The additional expected expenditure is $1-\pi$. Thus
\[
 K_{\mathrm R}=1-\pi/2,\qquad K_{\mathrm R}-K_{\mathrm A}=(1-\pi)^2>0.
\]
Under bilateral verification, the clearinghouse needs a larger subsidy than ex ante.

\subsection{Interim blocks}\label{app:blocks}
To find an interim block, we start with types at which the partners strictly gain. We must still account for their decisions at all other types.

Throughout this subsection, we assume that rebates are integrable. Fix an edge between $s$ and $t$, and let $s$ pay a wage $w$ to $t$. Since we allow negative wages, either partner can be the firm. We call $s$ the payer, $t$ the receiver, and the other agents outsiders. Let
\[
 d_s(x,y)=\E[u_s(t)-m_s\mid u_s=x,u_t=y],
 \qquad r_{st}(y)=\E[h_s\mid u_t=y]
\]
and define $d_t(y,x),r_{ts}(x)$ analogously. We call $d_s$ and $d_t$ the partners' gross gains from signing, measured before the wage and rebate. We compute these gains by integrating over the independent types of the outsiders. Take finite versions of the conditional rebates, changing them on null sets if necessary. By independence, conditioning also on the recipient's type does not change the expected rebate. For a receiver who accepts with probability $q_2(y)$ at type $y$, the payer's unnormalized expected gain at type $x$ is
\[
 \int q_2(y)[d_s(x,y)-w-r_{st}(y)]\dd\mu_t(y).
\]
If $\int q_2\dd\mu_t>0$, divide by this probability to obtain the payer's expected gain conditional on the receiver's acceptance. For the receiver, use the analogous expression with $+w$. We call an acceptance probability a strategy.

\begin{lemma}\label{lem:fixed}
Fix a mechanism with integrable rebates, a wage $w$, and positive-probability sets $A,B$ of payer and receiver types. Suppose the payer strictly gains at every type in $A$ against every acceptance probability equal to one almost everywhere on $B$, and conversely for the receiver at every type in $B$. Suppose also that each side's indifference set has measure zero against every such opposing strategy. Then the pair has an interim block at $w$.
\end{lemma}
\begin{proof}

Restrict the strategies $q_1$ and $q_2$ to measurable $[0,1]$-valued functions equal to one almost everywhere on $A$ and $B$, respectively. These convex sets are weak-star compact in the respective $L^\infty$ spaces. To verify that the bounds are weak-star closed, test against all nonnegative $L^1$ functions. On $A$ we require $\int_A(1-q_1)\dd\mu_s=0$, and similarly for $B$. Compactness follows from Banach--Alaoglu. The payer's expected gain is
\[
 \int q_1(x)q_2(y)[d_s(x,y)-w-r_{st}(y)]\dd\mu_s(x)\dd\mu_t(y).
\]

The receiver's expected gain is analogous. Both objectives are bilinear and jointly continuous on the strategy sets. Indeed, approximate each payoff kernel in $L^1(\mu_s\otimes\mu_t)$ by finite sums of products of an integrable function of $x$ and an integrable function of $y$. Since both strategies take values in $[0,1]$, the error in each expected gain is at most the $L^1$ error in the corresponding kernel, uniformly over strategies. The joint best-response correspondence has nonempty compact convex values and a closed graph. It is therefore upper hemicontinuous on this compact domain. By the Fan--Glicksberg fixed-point theorem \citep{fan,glicksberg}, a mutual best response exists.

Each partner strictly gains at the types where we require acceptance, and the indifference sets are null. Hence each strategy equals the indicator of its strict-gain set almost everywhere. The strict-gain sets are measurable. Against any opposing strategy, the gross gain is continuous in the agent's own report and the conditional rebate is independent of it. Replace both strategies by these indicators. Since we change them only on null sets and each section of the payoff kernel is integrable, the gain is unchanged at \emph{every} own report. Thus the two sets satisfy the strict acceptance equations exactly and have positive probability.
\end{proof}

To check the indifference hypothesis of \autoref{lem:fixed}, we condition on the other partner's acceptance. The payer's \emph{indifference threshold} is its expected rebate plus $w$, and the receiver's is its expected rebate minus $w$. A partner is indifferent when its expected gross gain equals its threshold, which does not depend on its own type.

\begin{lemma}\label{lem:indifference}
Suppose the prior is regular and rebates are integrable.

\textup{(i)} Fix either partner and any opposing strategy with positive probability of acceptance. If the partner's threshold is strictly negative, its indifference set is null.

\textup{(ii)} Let $B$ be a measurable set of receiver types. Suppose the receiver $t$ has another feasible partner $s'$ and, for some $\gamma>0$, $u_t(s')>u_t(s)+\gamma$ on a positive-probability subset of $B$. At every wage, the payer's indifference set is null against every receiver strategy equal to one almost everywhere on $B$.
\end{lemma}

\begin{proof}
Fix a receiver strategy with positive probability of acceptance. Vary $u_s(t)$, holding all other values fixed. Write $V=\max\{u_s(t)+\omega_1,\omega_0\}$, where $u_s(t)+\omega_1$ is the maximum surplus with the edge and $\omega_0$ the maximum without it. Then
\begin{equation}
 u_s(t)-m_s=\min\{u_s(t)+V(0_s,u_{-s})-\omega_0,\ V(0_s,u_{-s})-\omega_1\}.       \label{eq:plateau}
\end{equation}
At $0_s$, the best matching with $st$ produces $\omega_1$, so the second term is nonnegative. The realized gross gain is nondecreasing in $u_s(t)$. Let $f(z)$ be its expectation at $u_s(t)=z$ conditional on the receiver's acceptance. By independence, we average over the same distribution of the other agents' types for every $z$.

\textup{(i)} If $f(z)<0$, the first term in \eqref{eq:plateau} is negative with positive conditional probability. For any $z'>z$, this term increases while the second remains nonnegative. The minimum therefore rises strictly on this event and never falls elsewhere. Thus $f(z')>f(z)$, so $f$ can equal a strictly negative threshold at most once. Interchanging $s$ and $t$ gives the same conclusion for the receiver.

\textup{(ii)} Suppose the receiver's strategy equals one almost everywhere on $B$. Then $u_t(s')>u_t(s)+\gamma$ with positive probability conditional on acceptance. Let $D$ be the number of agents and put $\xi=\gamma/(2D)$. Full support gives positive probability to the event that $s'$ values $t$ above $1-\xi$ and all other values reported by outsiders are below $\xi$. This event is independent of the receiver's type and acceptance decision. When both events occur, total surplus in any matching with $st$ is at most $1+u_t(s)+(D-2)\xi$. Matching only $s'$ to $t$ yields more than $1-\xi+u_t(s')$, strictly above that bound since $(D-1)\xi<\gamma$.

Thus with positive conditional probability every efficient matching omits $st$ for all values of $u_s(t)$. The realized gross gain then has slope one throughout. Elsewhere it is nondecreasing. Hence $f$ is strictly increasing and can equal the threshold at most once at any wage.

In either case, once we fix the agent's other coordinates, indifference occurs at most once as its value for the partner varies. By absolute continuity and Fubini's theorem, the indifference set is null.
\end{proof}

\subsection{Approximating the star}\label{app:information}
Suppose an agent $a$ has at least $J\geq2$ feasible partners. Select $J$ edges incident to $a$ and call the rest extra. We refer to $a$ as the worker and her $J$ partners on these edges as the selected firms. If $a$ is a firm, the same argument applies with the sign of the wage reversed.

Fix $p\in(0,1)$. Let $\mu^*$ extend the prior in \autoref{sec:example} by setting all values on extra edges to zero. Each selected firm values hiring $a$ at one. With probability $p$ the worker values all firms at zero. Otherwise she values one selected firm at one and all others at zero, with each selected firm equally likely to be her favorite.

Put $\rho=p+(1-p)/J$. We establish two claims about regular priors near $\mu^*$.

\textit{Convergence.} Along every sequence of regular priors converging weakly to $\mu^*$,
\begin{equation}\label{eq:limits}
 (S,K_{\mathrm A},K_{\mathrm I},K_{\mathrm R})\longrightarrow
 \left(p,p,\frac{Jp}{1+(J-1)p},\min\{1,Jp\}\right).
\end{equation}

\textit{Strict ex ante slack.} Along some such sequence, $K_{\mathrm A}<S$ at every index.

\begin{proof}[Proof of sufficiency in part~\textup{(i)} given the two claims]
Since $\max\{p,1/J\}<\rho<1$, we have $p<p/\rho<\min\{1,Jp\}$. The weak topology on priors is metrizable since the report space is a finite product of compact cubes. Thus $S<K_{\mathrm I}<K_{\mathrm R}$ at every regular prior in some open neighborhood of $\mu^*$. Otherwise we could choose a sequence of regular priors converging to $\mu^*$ along which this ordering fails, contrary to \eqref{eq:limits}.

At $\mu^*$, however, $K_{\mathrm A}=S=p$. Consider the regular priors in this neighborhood at which $K_{\mathrm A}<S$. This set is nonempty by the second claim and relatively open since $S$ is continuous and $K_{\mathrm A}$ is the maximum of finitely many continuous functions by \autoref{lem:ea}. Throughout this set $K_{\mathrm A}<S<K_{\mathrm I}<K_{\mathrm R}$, as required.
\end{proof}

\begin{proof}[Proof of convergence]
Take any sequence $(\mu^n)$ of regular priors converging weakly to $\mu^*$. We suppress $n$ where convenient. Marginal distributions converge as well. For each marginal atom of $\mu^*$, take its sup-norm neighborhood of radius $\delta=\delta_n\downarrow0$. Choose the radii below $1/3$ and let them shrink slowly enough that each neighborhood's probability tends to the mass of its atom. This is possible by a diagonal argument since, for any fixed radius below $1/3$, the finitely many neighborhood boundaries have zero probability under the limiting marginals.

Call reports in these neighborhoods typical. Write $T_j$ for firm $j$'s typical set. For the worker, let $N$ be the neighborhood of the type with no favorite and $F_j$ that of the type who favors $j$. Thus $\mu_j(T_j)\to1$, $\mu_a(N)\to p$ and $\mu_a(N\cup F_j)\to\rho$.

On a selected edge $ja$ the limiting gross gains $(d_j,d_a)$ are $(1,0)$ with no favorite, $(0,0)$ when the worker favors $j$ and $(1,-1)$ when she favors another firm. On typical report pairs the errors are uniformly $o(1)$. Indeed, the realized gains are uniformly continuous on the compact report space, and by independence the probability of an atypical outsider conditional on the pair's reports tends uniformly to zero. The gains lie in $[-1,1]$. At $\mu^*$, extra edges add no surplus and have nonpositive expected gains. Thus $S=K_{\mathrm A}=p$ by \autoref{sec:example} and \autoref{lem:ea}, so both quantities converge to $p$ by continuity.

\medskip
\noindent\textit{Lower bound under interim contracting.}
Fix $0<c<p/\rho$ and choose $\varepsilon>0$ with $c+\varepsilon<p/\rho$. Consider any rebates with total expected bill at most $c$. Write $k_s=\E[h_s]$ and choose a selected firm $j$ with the smallest expected rebate. Then $k_j\leq(c-k_a)/J$. Test the wage $w=k_a+\varepsilon$.

We verify the hypotheses of \autoref{lem:fixed} with $A=T_j$ and $B=N\cup F_j$. Against any worker strategy equal to one almost everywhere on $B$, every firm type in $T_j$ has unnormalized gain at least
\[
 p-\rho w-k_j-o(1)\ \geq\ p-\rho(c+\varepsilon)-o(1)>0
\]
for all sufficiently large indices. Indeed, the integral over $B$ before rebates is $p-\rho w+o(1)$. On the remaining typical worker types the firm's limiting gross gain less the wage is $1-w>0$. The second inequality uses $k_j\leq(c-k_a)/J\leq \rho(c-k_a)$.

Conversely, against any firm strategy equal to one almost everywhere on $T_j$, each worker type in $B$ has unnormalized gain at least $w-k_a-o(1)=\varepsilon-o(1)>0$, since her limiting gross gain there is zero. Both bounds are uniform over the rebates and strategies considered. Before rebates the contribution of atypical types is $o(1)$ since $0<w<1$. By independence and nonnegativity, each agent's unnormalized forgone rebate is at most its expected rebate.

The worker's expected rebate conditional on firm acceptance is at most $k_a/\mu_j(T_j)\leq k_a+o(1)<w$, since $k_a\leq c$ and $\mu_j(T_j)\to1$. Her threshold is negative, so \autoref{lem:indifference}\textup{(i)} applies. For any other selected firm $i$, positive density gives positive probability in $N$ to types with $u_a(i)>u_a(j)+\delta/4$. Hence \autoref{lem:indifference}\textup{(ii)} applies to firm $j$. By \autoref{lem:fixed} the pair blocks. Since $c$ was arbitrary, $\liminf K_{\mathrm I}\geq p/\rho$.

\medskip
\noindent\textit{Upper bound under interim contracting.}
Give the worker $p/\rho$. In addition, give every agent $\eta>0$ and two more if any feasible partner reports an atypical type. No rebate depends on the recipient's report. The extra payment of two costs $o(1)$ in expectation. It covers the entire production of any pair with an atypical report. On extra edges typical partners produce at most $2\delta$, so eventually no extra pair blocks even under verification.

Suppose a selected firm $j$ and the worker block at a wage $w$. If the worker accepts anywhere in $N$, she accepts throughout $F_j$. Her advantage from $j$ over any other option, including remaining unmatched, is at most $\delta$ in $N$ and at least $1-2\delta>\delta$ in $F_j$. Holding other reports fixed, move from $N$ to $F_j$. For each matching, surplus less $u_a(j)$ weakly falls, with equality if $j$ hires her. So does $V-u_a(j)$, and hence $u_a(j)-m_a$ weakly rises. Neither her rebate nor the distribution of other reports given firm acceptance depends on her type.

By independence, conditioning on agreement gives the same probability of $N$ as conditioning on the worker's acceptance alone. This probability is at most
\[
 \frac{\mu_a(N)}{\mu_a(N\cup F_j)}=p/\rho+o(1),
\]
since either no type in $N$ accepts or every type in $F_j$ does.

On typical pairs the limiting joint gain is one in $N$ and zero elsewhere. If either partner is atypical, the extra payment of two covers the joint gain. The wage cancels, so conditional on agreement the partners' expected gains sum to at most
\[
 \Pr(N\mid\text{agreement})-p/\rho-2\eta+o(1)\leq -2\eta+o(1)<0.
\]
The error is uniform even if agreement is rare. This contradicts the strict gain each partner expects conditional on agreement. With $D$ agents the bill tends to $p/\rho+D\eta$. Letting $\eta$ decrease to zero gives $\limsup K_{\mathrm I}\leq p/\rho$.

\medskip
\noindent\textit{Bilateral verification.}
Fix a mechanism with a finite expected bill that deters all pairs under verification. Again choose a selected firm $j$ with the smallest expected rebate. Averaging \eqref{eq:verified} over $T_j\times N$ gives
\[
 1-o(1)\leq \frac{k_a}{\mu_j(T_j)}+\frac{k_j}{\mu_a(N)}
 \leq \frac{k_a+Jk_j}{\min\{\mu_j(T_j),J\mu_a(N)\}}.
\]
The first inequality uses independence, nonnegativity and the restriction that rebates depend only on others' reports. The total bill is at least $k_a+Jk_j$, so $\liminf K_{\mathrm R}\geq\min\{1,Jp\}$.

For the reverse bound, replace the worker's $p/\rho$ by either one for the worker in every state or one for each selected firm whenever the worker reports in $N$. Either rule covers the limiting joint gain on every typical selected pair. Retain the payments of $\eta$ to cover the uniform errors and the extra payments for atypical reports. The cheaper rule gives a total bill converging to $\min\{1,Jp\}+D\eta$. Letting $\eta$ decrease to zero completes the proof of \eqref{eq:limits}.
\end{proof}

\begin{proof}[Proof of strict ex ante slack]
Starting from $\mu^*$, lower each selected firm's value for the worker from one to $1-t$, where $0<t<1$. Leave all other values unchanged. When the worker has no favorite, all VCG payoffs are zero, so revenue and each selected pair's gross joint gain are $1-t$. When she has a favorite, surplus is $2-t$. It falls to $1-t$ when she reports zero and to one when her favorite reports zero. Thus the worker earns one and her favorite earns $1-t$ under VCG. Revenue is zero, and the gross joint gain is zero with her favorite and $-t$ with any other selected firm. Thus
\[
 S=p(1-t),\qquad K_{\mathrm A}=\max\{0,S-(1-\rho)t\}<S.
\]
Indeed, the worker favors a rival with probability $1-\rho$, each matching uses at most one selected edge, and extra edges have nonpositive gains (\autoref{lem:ea}).

These priors converge to $\mu^*$ as $t\downarrow0$. For each $t$, approximate the modified prior by regular product priors, spreading each marginal atom uniformly over a small neighborhood within the report domain and mixing each marginal with a small share of the uniform law on that domain. As the radii and mixing probabilities vanish, the resulting draws converge in probability to the original draws. By continuity of $S-K_{\mathrm A}$, we can preserve the strict inequality while staying within distance $t$ of the modified prior in a metric for weak convergence.
\end{proof}

\subsection{Approximating the path}\label{app:reversal}
In \autoref{sec:path}, we gave the two middle agents a small extra rebate at $\pi=2/3$. Here we give every agent an extra rebate throughout the range $2/3\leq\pi<1$. The partners forgo the extra rebates only when they agree. We therefore need an error bound proportional to the probability of agreement and uniform over proposals.

\begin{proof}[Proof of sufficiency in part~\textup{(ii)}]
Suppose both members of a feasible pair $ja$ have an alternative partner. Together with their alternatives they form a path $i$--$a$--$j$--$b$. Use the generalized second prior of \autoref{sec:path}, with $2/3\le\pi<1$, on the path and set every other value to zero. At this limiting law the additional edges contribute no surplus, even when we replace any agent's report by zero. Hence the VCG payoffs are unchanged. No pair on an additional edge has a positive gain.

Take any sequence of product priors converging weakly to this law. We allow atoms. As in \autoref{app:information}, choose sup-norm radii $\delta=\delta_n\downarrow0$ so slowly that the probability of each limiting marginal atom's neighborhood tends to its mass. An agent is typical if its type lies in one of its neighborhoods. Write $H_s,L_s$ for the high and low neighborhoods of middle agent $s$. Their probabilities are $\pi+o(1)$ and $1-\pi+o(1)$, respectively. The probability of any atypical report tends to zero.

For each pair of typical reports on an edge, compare each partner's gross gain, defined in \autoref{app:blocks}, with its gain at the corresponding atoms under the limiting prior. Let $\varepsilon_n$ be the supremum of the absolute differences over all such reports, edges and partners at index $n$. Then $\varepsilon_n\to0$. Indeed, conditional on the two reports, the outsiders retain their independent marginal laws. The probabilities of their finitely many combinations of neighborhoods converge to the corresponding atom probabilities. On each combination we use uniform continuity of the realized gross gains and elsewhere their boundedness. We work at indices large enough that $\delta<1/4$, $\varepsilon_n<1/8$ and both neighborhoods of each middle agent have positive probability.

\medskip
\noindent\textit{Ex ante and under verification.}
By continuity of surplus and VCG payoffs and the finite maximum in \autoref{lem:ea}, $S\to\pi-\pi^2/2$ and $K_{\mathrm A}\to3\pi/2-\pi^2$. For verification, as in \autoref{sec:path}, assign masses $1-\pi$, $1-\pi$ and $2\pi-1$ to the two mixed rectangles and the high-high rectangle, respectively. Multiply all three masses by
\[
 \lambda=\min_{s\in\{j,a\}}\left\{1,\frac{\mu_s(H_s)}{\pi},
                   \frac{\mu_s(L_s)}{1-\pi}\right\}\longrightarrow1.
\]
Divide each scaled mass by its rectangle's probability to obtain the weight on the middle pair there. Set all other weights to zero. Fix a report by middle agent $s$. Averaging the weight over the other partner's type gives $\lambda\pi/\mu_s(H_s)$ on $H_s$, $\lambda(1-\pi)/\mu_s(L_s)$ on $L_s$, and zero elsewhere. These averages are at most one, so the weights are admissible. The joint gross gains converge uniformly to $3/4$ on the mixed rectangles and $1/2$ on the high-high rectangle. Thus \autoref{lem:verification} gives $\liminf K_{\mathrm R}\ge 2(1-\pi)(3/4)+(2\pi-1)/2=1-\pi/2$.

\medskip
\noindent\textit{Mediated negotiation.}
With $D$ agents, choose a constant $\eta>0$ such that $D\eta<\pi(1-\pi)/2$. Give each agent $\eta$ and two more if any feasible partner reports an atypical type. Pay each middle agent another $1/4$ if the other reports a typical high type. No rebate depends on the recipient's report. The expected bill tends to $\pi/2+D\eta$, strictly below limiting revenue.

On any edge with an atypical report the other partner receives at least two by waiting. On additional edges with typical reports, production is at most $2\delta$. On either outer edge with typical reports the joint gross gain is at most $\pi/4+o(1)$ and the middle agent expects $\pi/4+o(1)$ in high-type bonuses by independence. The constant rebates cover the errors. Thus eventually no pair on these edges can block even under verification.

Fix any schedule for the middle pair satisfying the participation and imitation constraints in \autoref{app:mediation}. Let $Q$ be the probability of agreement. For each middle agent $s$, let $M_s$ be the probability that the partners agree, $s$ has a type in $L_s$, and its partner $t$ has a type in $H_t$. The two events are disjoint, so $M=M_a+M_j\le Q$.

On the high-high and low-low rectangles, the joint gain from signing after rebates is at most $-2\eta+2\varepsilon_n$. On the two mixed rectangles it is at most $1/2-2\eta+2\varepsilon_n$. If either partner is atypical, the extra payment of two covers their entire production, so the joint gain is at most $-2\eta$. Transfers between the partners cancel. Since the error enters only upon agreement, it contributes at most $2\varepsilon_n Q$ to expected joint gains. Thus
\[
 \E U_a+\E U_j\le M/2-(2\eta-2\varepsilon_n)Q.
\]

To bound the same sum from below, consider a type $x\in H_s$ imitating a type $x'\in L_s$. As in \autoref{sec:path}, write $q_s(x',y)$ for the probability of agreement when $s$ has type $x'$ and $t$ has type $y$. The imitator faces the same transfers as the low type and forgoes the same rebate upon agreement. Thus the imitation constraint gives, for almost every $(x,x')\in H_s\times L_s$,
\[
 U_s(x)\ge U_s(x;x')=U_s(x')+\int q_s(x',y)\big[d_s(x,y)-d_s(x',y)\big]\,\dd\mu_t(y).
\]
By \autoref{sec:path}, the difference in gross gains at the limiting types is $1/4$ against a high partner and $3/4$ against a low partner. Hence the bracketed difference is at least $1/4-2\varepsilon_n$ on $H_t$ and $3/4-2\varepsilon_n$ on $L_t$.

Even against an atypical partner the difference is nonnegative. Hold all other reports fixed. Moving from $x'$ to $x$ raises $u_s(t)$ by at least $3/4-2\delta$. On a matching containing $st$, total value rises by the same amount. On a matching that omits $st$, it increases by at most $\delta$, since all of $s$'s other values are within $\delta$ of zero. Since $3/4-2\delta>\delta$, $V-u_s(t)$ weakly falls while $V(0_s,u_{-s})$ stays fixed.

Average the imitation inequality over a fictitious type $x'$ drawn from $\mu_s$ conditional on $L_s$, independently of $t$'s type. The probability of agreement with a partner in $H_t$ under this draw is $M_s/\mu_s(L_s)$. By participation, $U_s(x')\ge0$ almost surely. Keeping only the contribution from $H_t$ and integrating over $H_s$ gives
\[
 \int_{H_s} U_s(x)\,\dd\mu_s(x)
 \ge \frac{\mu_s(H_s)}{\mu_s(L_s)}(1/4-2\varepsilon_n)M_s .
\]
For each $s$, the coefficient of $M_s$ converges to $\pi/[4(1-\pi)]$. Let $e_n$ be the largest of $2\varepsilon_n$ and the two coefficients' absolute deviations from this limit. Then $e_n\to0$. The same $e_n$ works for every schedule. Summing over the two agents and using participation for all remaining types, we obtain
\[
 \left(\frac{\pi}{4(1-\pi)}-e_n\right)M
 \le \E U_a+\E U_j\le M/2-(2\eta-e_n)Q .
\]
Since $\pi\ge2/3$, we have $\pi/[4(1-\pi)]\ge1/2$. Hence
\[
 (2\eta-e_n)Q\le e_n M\le e_n Q.
\]
Once $e_n<\eta$, this forces $Q=0$. A mediated block requires agreement with positive probability.

\medskip
\noindent\textit{Openness.}
We have $K_{\mathrm A}-S\to\pi(1-\pi)/2>0$ and $\liminf(K_{\mathrm R}-K_{\mathrm A})\ge (1-\pi)^2>0$. The rebates above deter mediated blocks at a cost below $S$ for all sufficiently large $n$. Hence eventually $K_{\mathrm I}\le K_{\mathrm M}<S<K_{\mathrm A}<K_{\mathrm R}$. Since the sequence was arbitrary and the weak topology is metrizable, the strict inequalities hold throughout a weak neighborhood of the limiting law among product priors. To approximate that law by regular priors, replace each marginal atom by a uniform draw in a shrinking neighborhood within the report cube and mix each marginal with a vanishing positive weight on the uniform law over the whole cube. Taking products, we obtain regular priors in the neighborhood. Its intersection with the regular priors is therefore nonempty and relatively open.
\end{proof}


\begin{thebibliography}{99}
\setstretch{1.291}
\bibitem[Che and Kim(2009)]{ck} Che, Yeon-Koo and Jinwoo Kim (2009). \href{https://doi.org/10.1016/j.jet.2008.07.004}{Optimal Collusion-Proof Auctions}. \emph{Journal of Economic Theory} 144, 565--603.
\bibitem[Du and Livne(2016)]{dulivne} Du, Songzi and Yair Livne (2016). \href{https://econweb.ucsd.edu/~sodu/unraveling_DuLivne.pdf}{Rigidity of Transfers and Unraveling in Matching Markets}. Working paper, January~10.
\bibitem[Dutta and Rajiv~Vohra(2005)]{dv} Dutta, Bhaskar and Rajiv Vohra (2005). \href{https://doi.org/10.1016/j.mathsocsci.2005.02.006}{Incomplete Information, Credibility and the Core}. \emph{Mathematical Social Sciences} 50, 148--165.
\bibitem[Echenique and Pereyra(2016)]{ep} Echenique, Federico and Juan Sebastián Pereyra (2016). \href{https://doi.org/10.3982/TE1831}{Strategic Complementarities and Unraveling in Matching Markets}. \emph{Theoretical Economics} 11, 1--39.
\bibitem[Fainmesser(2013)]{fainmesser} Fainmesser, Itay P. (2013). \href{https://doi.org/10.1016/j.jet.2012.12.016}{Social Networks and Unraveling in Labor Markets}. \emph{Journal of Economic Theory} 148, 64--103.
\bibitem[Fan(1952)]{fan} Fan, Ky (1952). \href{https://doi.org/10.1073/pnas.38.2.121}{Fixed-Point and Minimax Theorems in Locally Convex Topological Linear Spaces}. \emph{Proceedings of the National Academy of Sciences of the United States of America} 38, 121--126.
\bibitem[Forges(2004)]{forges} Forges, Françoise (2004). \href{https://doi.org/10.1016/j.mathsocsci.2003.07.004}{The Ex Ante Incentive Compatible Core of the Assignment Game}. \emph{Mathematical Social Sciences} 47, 135--151.
\bibitem[Glicksberg(1952)]{glicksberg} Glicksberg, I. L. (1952). \href{https://doi.org/10.1090/S0002-9939-1952-0046638-5}{A Further Generalization of the Kakutani Fixed Point Theorem, with Application to Nash Equilibrium Points}. \emph{Proceedings of the American Mathematical Society} 3, 170--174.
\bibitem[Holmstr\"om(1979)]{holm} Holmström, Bengt (1979). \href{https://doi.org/10.2307/1911954}{Groves' Scheme on Restricted Domains}. \emph{Econometrica} 47, 1137--1144.
\bibitem[Jagadeesan, Segal, and Tordjman(2026)]{jst} Jagadeesan, Ravi, Ilya R. Segal, and Alex Tordjman (2026). \href{https://papers.ssrn.com/sol3/papers.cfm?abstract_id=7485598}{Robustly Efficient Implementation under Collusion: Holdout Threats and the Anti-Core}. Working paper, September~18.
\bibitem[Li and Rosen(1998)]{lr} Li, Hao and Sherwin Rosen (1998). \href{https://ideas.repec.org/a/aea/aecrev/v88y1998i3p371-87.html}{Unraveling in Matching Markets}. \emph{American Economic Review} 88, 371--387.
\bibitem[Liu(2024)]{liu24} Liu, Qingmin (2024). \href{https://doi.org/10.1016/bs.hesmat.2024.10.004}{Matching with Incomplete Information}. In \emph{Handbook of the Economics of Matching}, vol.~1, 237--274. Elsevier.
\bibitem[Makowski and Mezzetti(1994)]{MM94} Makowski, Louis and Claudio Mezzetti (1994). \href{https://doi.org/10.1006/jeth.1994.1079}{Bayesian and Weakly Robust First Best Mechanisms: Characterizations}. \emph{Journal of Economic Theory} 64, 500--519.
\bibitem[Myerson(2007)]{myerson} Myerson, Roger B. (2007). \href{https://doi.org/10.1016/j.jet.2006.08.002}{Virtual Utility and the Core for Games with Incomplete Information}. \emph{Journal of Economic Theory} 136, 260--285.
\bibitem[Ostrovsky and Schwarz(2010)]{os} Ostrovsky, Michael and Michael Schwarz (2010). \href{https://doi.org/10.1257/mic.2.2.34}{Information Disclosure and Unraveling in Matching Markets}. \emph{American Economic Journal: Microeconomics} 2, 34--63.
\bibitem[Pavlov(2008)]{pavlov} Pavlov, Gregory (2008). \href{https://www.econtheory.org/ojs/index.php/te/article/viewArticle/20080383}{Auction Design in the Presence of Collusion}. \emph{Theoretical Economics} 3, 383--429.
\bibitem[Peivandi and Rakesh V.~Vohra(2021)]{pv} Peivandi, Ahmad and Rakesh V. Vohra (2021). \href{https://doi.org/10.3982/ECTA15579}{Instability of Centralized Markets}. \emph{Econometrica} 89, 163--179.
\bibitem[Roth and Xing(1994)]{rx} Roth, Alvin E. and Xiaolin Xing (1994). \href{https://www.jstor.org/stable/2118042}{Jumping the Gun: Imperfections and Institutions Related to the Timing of Market Transactions}. \emph{American Economic Review} 84, 992--1044.
\bibitem[Akhil~Vohra(2025)]{vohra} Vohra, Akhil (2025). \href{https://doi.org/10.1257/mic.20230233}{Unraveling and Inefficient Matching}. \emph{American Economic Journal: Microeconomics} 17, 415--453.
\bibitem[Rajiv~Vohra(1999)]{rvohra} Vohra, Rajiv (1999). \href{https://doi.org/10.1006/jeth.1999.2512}{Incomplete Information, Incentive Compatibility, and the Core}. \emph{Journal of Economic Theory} 86, 123--147.
\bibitem[Rakesh V.~Vohra(2011)]{vohra2011} Vohra, Rakesh V. (2011). \href{https://doi.org/10.1017/CBO9780511835216}{\emph{Mechanism Design: A Linear Programming Approach}}. Econometric Society Monographs, No.~47. Cambridge University Press.
\bibitem[Yenmez(2013)]{yenmez} Yenmez, M. Bumin (2013). \href{https://doi.org/10.1257/mic.5.4.120}{Incentive-Compatible Matching Mechanisms: Consistency with Various Stability Notions}. \emph{American Economic Journal: Microeconomics} 5, 120--141.
\bibitem[Yenmez(2015)]{yenmez2015} Yenmez, M. Bumin (2015). \href{https://doi.org/10.1007/s00182-014-0444-8}{Incentive Compatible Market Design with Applications}. \emph{International Journal of Game Theory} 44, 543--569.
\bibitem[Yenmez(2026)]{yenmezfinancing} Yenmez, M. Bumin (2026). \href{https://arxiv.org/abs/2612.36011}{Self-Financing Efficient Trade in Networks}. Working paper, arXiv:2612.36011.
\end{thebibliography}
\end{document}